\documentclass[%
reprint,
superscriptaddress,
 amsmath,amssymb,
 aps,
 prl,
nolongbibliography
aps,prl,twocolumn]{revtex4-2}

\usepackage{graphicx}
\usepackage{dcolumn}
\usepackage{bm}
\usepackage{float}
\begin{document}

\preprint{APS/123-QED}

\title{
Reducing Anomalous Wavelength-Dependent Drifts in \\ Broad Bandwidth Fabry-Pérot Astro-Etalons}

\author{Addison Getz}
\email{addison.getz@colorado.edu}
\affiliation{Department of Electrical, Computer and Energy Engineering, University of Colorado Boulder, Boulder, CO 80309, USA}
\author{Molly Kate Kreider}
\email{mollykate.kreider@colorado.edu}
\affiliation{Department of Electrical, Computer and Energy Engineering, University of Colorado Boulder, Boulder, CO 80309, USA}
\affiliation{Department of Physics, University of Colorado Boulder, Boulder, CO 80309, USA}
\author{Scott A. Diddams}
\email{scott.diddams@colorado.edu}
\affiliation{Department of Electrical, Computer and Energy Engineering, University of Colorado Boulder, Boulder, CO 80309, USA}
\affiliation{Department of Physics, University of Colorado Boulder, Boulder, CO 80309, USA}

\date{\today}

\begin{abstract}
Fabry-Pérot etalons are used as primary or secondary calibrators in many astronomical spectrographs for extreme precision radial velocity detection due to their simplicity, comparatively low cost, and technical robustness. However, recent work has shown anomalous chromatic drift
behavior in which modes at different wavelengths can simultaneously drift upwards or downwards in frequency. This surprising result has been attributed not to the etalon spacer, but to material expansion of the outermost layers of the complicated multi-layer dielectric mirrors. Here, we show
that the anomalous chromatic drift is directly tied to the reflective phase of the mirror stack as a whole. We then present a genetic algorithm method that employs this reflective phase as an optimization parameter. As an example, we present several improved mirror designs for the Habitable-zone Planet Finder (HPF) etalon that have reduced phase excursion by up to a factor of 11 over the bandwidth of 810-1280 nm. The approach we introduce is directly applicable to the design of mirrors for any Fabry-Pérot cavity and provides a path towards etalons with lower and more predictable drift.
This should be valuable for the most demanding broad bandwidth astro-etalons, as well as other applications in precision spectroscopy.
\end{abstract}

\maketitle

\section{Introduction}
The detection and characterization of exoplanets have been central objectives of modern astronomy since their existence was first confirmed. The radial velocity (RV) method of exoplanet detection, which enabled the first detection of an exoplanet orbiting a Sun-like star \cite{mayor1995jupiter}, remains a fundamental technique in exoplanet research. By measuring Doppler shifts in a host star’s spectrum, the RV method provides valuable insight into the presence and mass of orbiting planets. However, the technique faces significant challenges, particularly the extreme measurement precision required to resolve fractional wavelength shifts in stellar absorption lines approaching $10^{-10}$. For an earth-mass planet orbiting a Sun-like star, the induced radial velocity is approximately 10 cm/s, corresponding to a spectral shift 5 to 6 orders of magnitude smaller than the intrinsic width of a stellar absorption line. Detecting shifts of this scale requires exceptionally stable spectrographs and highly precise wavelength calibration \cite{Fischer_2016, burt2025precise}.

\begin{figure*}
    \centering
    \includegraphics[width=1\linewidth]{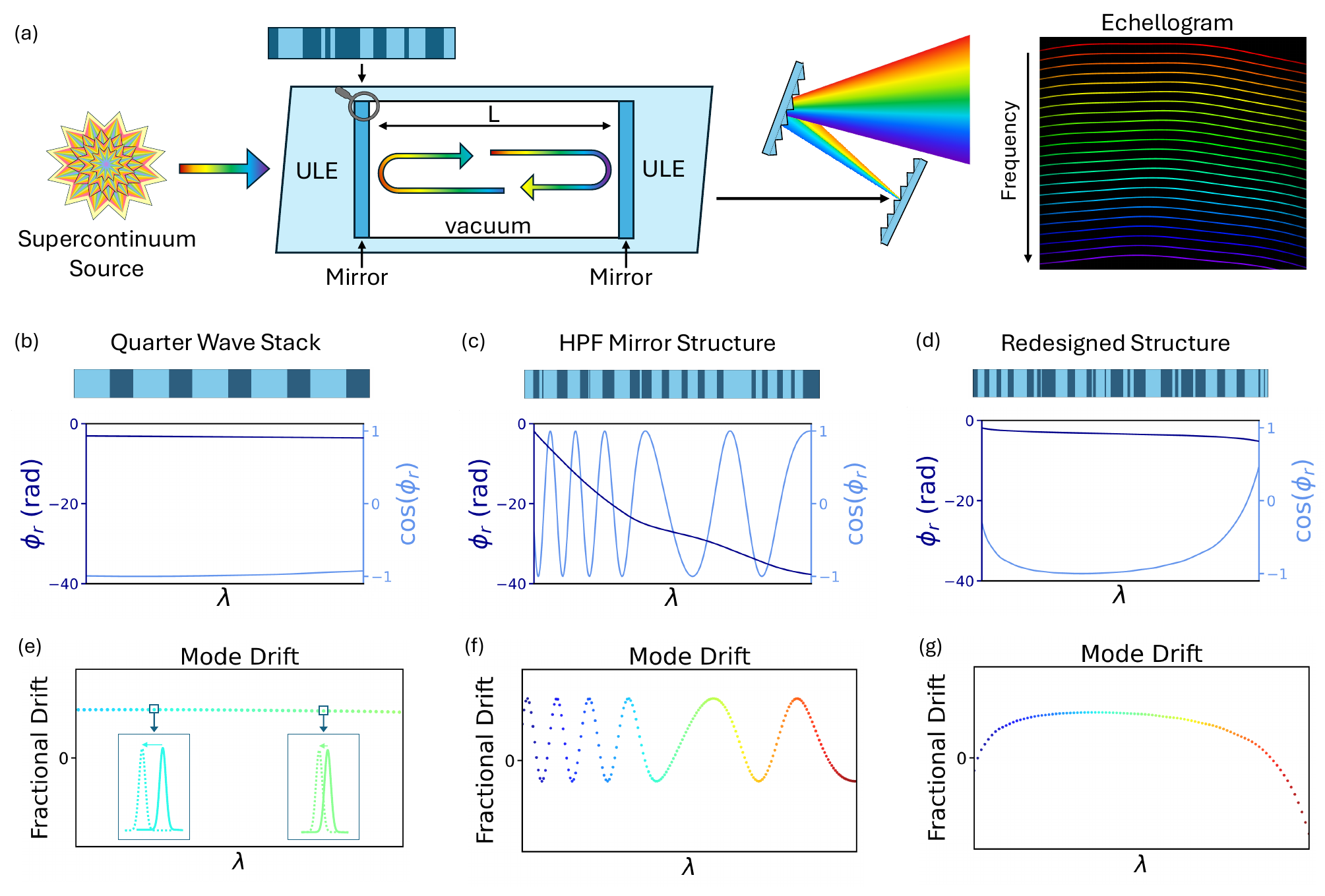}
    \caption{Introduction to chromatic drift of Fabry-Pérot (FP) etalons. (a) General use of FP etalons in RV detection process. The modes of a white light-illuminated FP etalon are fed into an echelle grating pair, which produces the calibration ticks in an echellogram. The reflective phase, $\phi_r$, and $\cos(\phi_r)$ are plotted for three different mirror structures: a quarter wave stack (b), which exhibits near ideal drift, the HPF mirror (c), and one of our redesigned mirrors (d). The corresponding fractional mode drifts stemming from a relaxation process in the outermost mirror layer are plotted in (e), (f), and (g), and we can see that these fractional mode drifts mirror the oscillatory behavior of $\cos(\phi_r)$. Therefore, by including $\phi_r$ (and, more specifically, the total excursion of $\phi_r$) as an optimization parameter in the mirror design, we can reduce the complexity of the chromatic mode drift.}
    \label{fig:introfig}
\end{figure*}

Traditional calibration sources, such as atomic emission lamps, provide well-characterized emission lines but are limited by uneven spectral coverage and long-term stability. Laser frequency combs (LFCs) offer an alternative, producing highly precise, uniformly spaced, and exceptionally stable spectral lines, making them an ideal choice for precision spectroscopy. However, their implementation is highly technical and their spectral coverage can be limited at shorter wavelengths. Fabry-Pérot (FP) etalons provide a promising alternative, producing a dense spectrum of regularly spaced transmission peaks across a broad wavelength range. As illustrated in Fig.~\ref{fig:introfig}a, an FP etalon consists of two highly reflective mirrors seperated by a cavity of length $L$, producing a spectrum of narrow transmission peaks that can be resolved by a astronomical spectrograph. Although their long term stability is generally inferior to LFCs, their relative simplicity and low cost have led to their widespread use in astronomical spectrographs, including the Habitable-zone Planet Finder (HPF) \cite{suvrath2012}, NEID \cite{schwab-2016}, ESPRESSO \cite{schmidt2022chromatic}, CARMENES \cite{carmenes-fp}, iLocator \cite{ilocator}, KPF \cite{KPF-fp}, MAROON-X \cite{maroonx-fp}, NIRPS \cite{nirp-fp}, SPIRou \cite{spirou-fp}, HARPS \cite{harps-fp}, and, soon, G-CLEF \cite{gclef-fp}.
    
The resonant frequencies of an FP etalon are determined by the physical and optical properties of its cavity, primarily the cavity length and the reflection phase of its mirrors. Changes in cavity length produce approximately uniform fractional shifts in resonant frequencies, meaning the drift of the entire spectrum can be characterized and corrected by monitoring a limited number of reference modes \cite{Schwab_2015,Betters:24,Tang_2023}. However, FP etalons also exhibit chromatic drift, in which different modes shift by different fractional amounts. As shown in Fig.~\ref{fig:introfig}f, this wavelength dependent behavior drift can exhibit complex oscillatory behavior, causing neighboring modes to experience substantially different drift. Such behavior complicates calibration, as measurements of a small number of reference modes cannot necessarily be extrapolated to correct drift across the entire spectrum. 

Previous studies have identified dielectric mirror coatings as a significant source of chromatic drift in the HPF, NEID, and ESPRESSO spectrographs \cite{Terrien2021, schmidt2022chromatic, Kreider2022}. In our previous work \cite{kreider2025quantification}, we showed that this chromatic drift could be attributed to thickness and index changes of the outermost two layers of the multilayer dielectric mirror coatings for the HPF and NEID etalons. Furthermore, we noted that the chromatic behavior shown in Fig.~\ref{fig:introfig}f appeared to be directly related to $\cos(\phi_r(\lambda))$, the cosine of the reflective phase of the mirror, although we previously did not quantitatively show why this is true. However, this implied that the reflective phase could in principle be used as a metric in the mirror design (Fig.~\ref{fig:introfig}f,g). More specifically, it implied that to reduce the oscillatory chromatic behavior, the relevant metric is the total phase excursion, or, equivalently, the average group delay, for a mirror with monotonically increasing or decreasing reflective phase.

This concept is illustrated in Fig.~\ref{fig:introfig}b-g. The simplest dielectric mirror design is a quarter-wave stack, which has relatively flat phase across its bandwidth (\ref{fig:introfig}b), corresponding to near-ideal mode drift when its outermost layer is perturbed (\ref{fig:introfig}e). However, quarter-wave stacks are generally not suitable for astro-etalons, as they lack sufficient bandwidth. The HPF mirrors have much more significant phase excursion, nearing 40 radians (\ref{fig:introfig}c), meaning that $\cos(\phi_r)$ has many oscillations, leading to correspondingly more complex mode drift behavior (\ref{fig:introfig}f). Ideally, we would like to design a mirror that has the bandwidth of the HPF stack and the phase excursion of the quarter-wave stack.

Multilayer dielectric mirrors are commonly designed using numerical optimization techniques, including genetic algorithms \cite{martin1995synthesis}, to achieve desired reflectivity, phase, and finesse characteristics. There is precedent for incorporating the reflective phase into this optimization process: for example, in low-order Fabry–Pérot interferometers, the penetration of light into dielectric coatings can contribute substantially to the effective cavity length, motivating the development of mirrors with reduced reflection group delay to maximize the free spectral range and accessible tuning range \cite{mielke1997measurements,evans2004optimizing,schwarze2002tunable}. In broadband optical cavities, particularly those employed in astronomical spectrograph calibration, complementary dielectric mirrors have been developed to minimize the round-trip group delay dispersion and maintain uniform resonance spacing over large spectral bandwidths \cite{chen2010broadband}. However, the impact of mirror design on chromatic drift complexity remains generally unexplored, and as such, typical optimization methods for astro-etalons do not include the phase excursion. Consequently, mirror structures with comparable reflectivity profiles may exhibit substantially different drift behavior, presenting an opportunity to improve astro-etalon stability through coating design.

In this work, we present a rigorous mathematical model to illuminate why the outermost layer relaxation follows $\cos(\phi_r)$, thus showing that the total phase excursion is a relevant metric for designing astro-etalons with reduced chromatic drift complexity. We demonstrate a genetic-algorithm-based approach to optimizing dielectric mirror coatings that incorporates this metric alongside conventional reflectivity objectives, using the HPF bandwith constraints as a test case. Using the optical transfer matrix method \cite{Kreider2022,landrytmm}, we evaluate candidate multilayer structures and optimize their optical properties to reduce the complexity of wavelength-dependent mode drift while maintaining sufficient finesse. By targeting smoother and more predictable drift behavior as shown in Fig.~\ref{fig:introfig}g, we present several example mirror designs which have up to a factor of 11 smaller phase excursion than the original HPF mirrors (Fig.~\ref{fig:introfig}d). This approach demonstrates the potential for mirror optimization to simplify the characterization and correction of long term chromatic drift in astronomical wavelength calibration. The analysis and method presented here is applicable, to our knowledge, to any astro-etalon design process, and, as such, offers a simple and elegant tool to combat complex chromatic drift in FP etalons. 

\section{Drift Behavior in Fabry-Pérot Mirror Coatings}

\begin{figure}[h]
    \centering
    \includegraphics[width=0.7\linewidth]{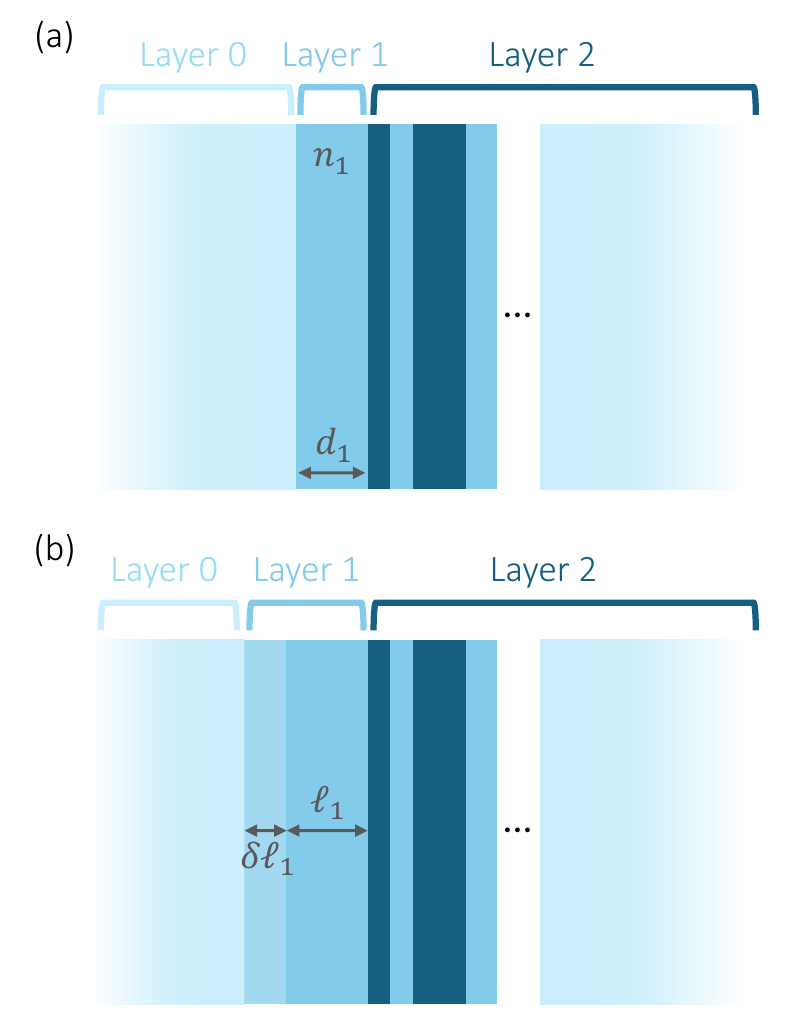}
    \caption{Schematic for mode drift derivation. (a) A generic three layer optical system. For our case, Layer 0 is the semi-infinite media preceding the mirror stack (typically air or vacuum), Layer 1 is the outermost layer of the mirror structure, and Layer 2 comprises the rest of the mirror and the substrate. (b) We model perturbations to the refractive index or thickness of Layer 1 as a perturbation to the optical path length, $\ell_1$.}
    \label{fig:theory}
\end{figure}

The sensitivity of the reflection phase of multilayer dielectric mirrors to perturbations in the optical thicknesses of individual layers has been studied extensively in the context of thermal noise in precision interferometry \cite{evans2008thermo,kondratiev2011thermal}. Here, we consider the particular case of a perturbation to the outermost layer of a dielectric mirror, Layer 1, as illustrated in Fig.~\ref{fig:theory}. We show that the resulting fractional frequency drift, $\delta f/f$, contains a term proportional to $\cos(\phi_r)$. 

We begin by writing the complex reflection coefficient $r$ for a generic three layer system,
\begin{equation}
    r = \frac{r_0 +e^{i\phi_1}r_1}{1+e^{i\phi_1}r_0r_1}.
    \label{eq:r}
\end{equation}
where $r_0$ is the Fresnel coefficient from the semi-infinite medium preceding the mirror stack (Layer 0) to the first mirror layer (Layer 1), and $r_1$ is the complex reflection coefficient from Layer 1 to Layer 2, as drawn. Layer 2 can generically include everything below the first layer in the mirror stack, including the tens of layers comprising the rest of the mirror system and substrate. $\phi_1$ is the total phase shift picked up in one round trip in the first layer, $\phi_1 = 4 \pi \ell_1 f /c$, where $\ell_1$ is the optical path length of the first layer, $\ell_1=n_1 d_1$, (where $n_1$ and $d_1$ are the refractive index and thickness of that layer, respectively). 

We model the outermost drift as a perturbation to $\ell_1$, $\delta\ell_1$, which could be caused by a change in the refractive index and/or layer thickness. This perturbation to $\ell_1$ causes a small change to $\phi_1$, $\delta\phi_1$. In this paper, we only consider the effect of the perturbation on the optical path length. Of course, a refractive index perturbation will cause drift that also includes the effect of changes the Fresnel reflection and transmission coefficients of the individual layer boundaries, so the solution we present here does not fully encapsulate a refractive index perturbation. However, our previous modeling results showed that when compared to a thickness perturbation, which is just an optical path length perturbation, perturbing the refractive index primarily adds a phase shift and envelope to the mode drift rather than changing its oscillatory behavior (see \cite{kreider2025quantification}, Supplementary Note 2). Therefore, considering only a phase shift perturbation is sufficient for our purposes of defining a proxy for mode drift chromatic complexity.

We want to know how perturbing $\phi_1$ perturbs $\phi_r$. To do this, we use the fact that $r = \sqrt{R}e^{i\phi_r}$ and find that, because $R>0$ and $\phi_1$ and $\phi_r$ are both real, that we can write:
\begin{equation}
    \frac{\delta \phi_r}{\delta \phi_1}=\operatorname{Im}({\frac{1}{r}\frac{\delta r}{\delta \phi_1})}.
    \label{eq:deriv}
\end{equation}

If we use Eq. \ref{eq:r} in Eq. \ref{eq:deriv}, we find that
\begin{equation}
    \frac{\delta \phi_r}{\delta \phi_1}= \frac{r_0}{r_0^2-1}[(\sqrt{R}+\frac{1}{\sqrt{R}})\cos \phi_r-(r_0+\frac{1}{r_0})],
    \label{eq:phideriv}
\end{equation}
which shows us that the perturbation to the total reflective phase has a term which oscillates like $\cos \phi_r$.

We now move to consider how this perturbation to the total reflective phase changes the mode structure of the cavity, and, in particular, $\delta f/f$. The resonance condition of the cavity is given by 
\begin{equation}
    f= \frac{c}{2 \pi L}(\pi m -\phi_r),
\end{equation}
where $m$ is the integer mode number and $L$ is the cavity length. If we perturb the cavity by changing the optical path length in the first layer, $\ell_1$, such that $f\rightarrow f+\delta f$ and $\phi_r\rightarrow \phi_r+\delta \phi_r$ (and, assuming the perturbation is small), we can write

\begin{equation}
    \frac{\delta f}{f}=\frac{-c}{2\pi L_\text{eff}f}\frac{\delta \phi_r}{\delta \ell_1}\delta \ell_1,
    \label{eq:fracclean}
\end{equation}

where $L_\text{eff}$ is the effective cavity length \cite{babic1992analytic,garmire2003theory}, including the mirror contribution, for a given frequency, 
\begin{equation}
    L_\text{eff}=(1+\frac{c}{2\pi L}\frac{\delta \phi_r}{\delta f})L.
\end{equation}

We know $\delta \phi_r / \delta \ell_1=(\delta \phi_r / \delta \phi_1)(\delta \phi_1/\delta \ell_1)=4\pi f/c$, so, combining Eqs. \ref{eq:phideriv} and \ref{eq:fracclean} finally lets us write
\begin{equation}
    \frac{\delta f}{f}=\frac{2 \delta \ell_1}{L_\text{eff}} \frac{r_0}{r_0^2-1}[(r_0+\frac{1}{r_0})-(\sqrt{R}+\frac{1}{\sqrt{R}})\cos \phi_r]
    \label{eq:fulldrift}
\end{equation}
For the cavities studied here, the mirror reflection group delays are small compared with the geometric round-trip propagation time, such that $L_\text{eff}\approx L$. $r_0$ and $R$ vary very little with frequency. Therefore, as expected, our final mode drift expression is approximately of the form
\begin{equation}
    \frac{\delta f}{f} =A+B\cos \phi_r,
\end{equation}
where $A$ and $B$ are constants.

Thus, we have shown that the fractional frequency drift, $\delta f/f$, contains a term that oscillates like $\cos(\phi_r)$ when the optical path length in the first layer, $\ell_1$, is perturbed. Of course, $\cos(\phi_r)$ cycles once for every accrual of $2\pi$, meaning that our mode drift also cycles once for every accrual of $2\pi$. Therefore, reducing the total phase excursion of the mirror phase reduces the number of oscillations of our mode drift.

\section{Mirror Optimization}
The mirror coatings considered in this study are designed for an FP etalon used with the HPF spectrograph~\cite{suvrath2012}, which operates over a wavelength range of approximately 810-1280~nm. The existing etalon has a free spectral range of approximately 30 GHz and a target finesse of $\mathcal{F}=40$, corresponding to a mirror reflectance of approximately $R=92\%$~\cite{Jennings:20,Terrien2021}. The objective of this optimization is to develop dielectric mirror coatings that maintain these reflectivity characteristics while reducing the complexity of the mode drift, as quantified by the oscillations across the spectral bandwidth. In particular, we do this by minimizing the total phase excursion, as discussed.

\subsection{Genetic Algorithm}

\begin{figure}[t!]
    \centering
    \includegraphics[width=1\linewidth]{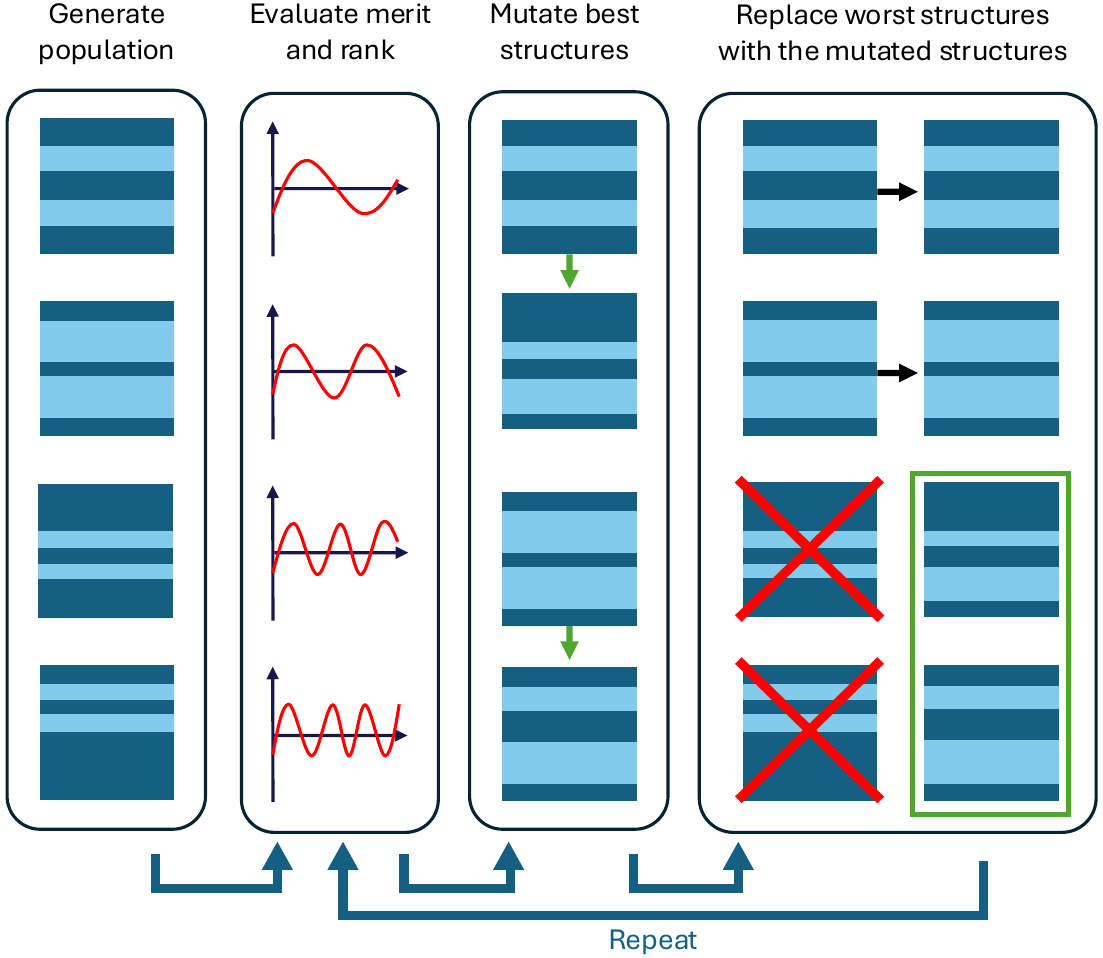}
    \caption{Overview of the genetic algorithm used for mirror design optimization. An initial population of mirror structures is randomly generated, evaluated using a merit function, and ranked according to performance. This highest scoring structures undergo random mutations, producing new candidate designs that replace the lowest scoring structures. This process is repeated across successive generations until the algorithm converges toward an optimized mirror design.}
    \label{fig:genAlg}
\end{figure}

We implemented a genetic algorithm (GA) to optimize multilayer dielectric mirror coatings composed of alternating SiO\textsubscript{2} and Nb\textsubscript{2}O\textsubscript{5} layers with varying thicknesses. Such genetic algorithms have long been used in the design of dielectric mirrors \cite{martin1995synthesis}. The optimization process is illustrated in Fig.~\ref{fig:genAlg}. The algorithm mimics natural selection by first generating a random population of $\sim 100$ mirror structures, as shown in step 1 of Fig.~\ref{fig:genAlg}. Each structure is generated with a fixed number of layers and individual layer thicknesses constrained to 12.5-350 nm. The number of layers was determined through parameter sweeps of the 20-60 layer range, with multiple runs performed at each layer count. Structures containing 34-48 layer showed the most promise, while increasing layers beyond this range generally led to diminishing performance. Following initialization, each structure is evaluated by a merit function which considers three metrics: the reflectance range, the average reflectance, and the unwrapped reflection phase normalized by $2\pi$, which serves as a proxy for oscillations in cavity mode drift. These metrics are assigned weights according to their relative importance and combined to produce a merit score for each structure.

These structures are then ranked from highest to lowest merit score, and the lowest scoring half of the population are discarded. As shown in Fig.~\ref{fig:genAlg}, each structure in the surviving half undergoes mutation, during which individual layers have a specified probability of having their thickness modified. The magnitude of each modification is sampled from a Gaussian distribution, allowing for small, randomized variations in the layer thicknesses. The mutated structures are combined with the surviving parent structures to form the next generation, maintaining a constant population size while preserving the highest performing candidates. This process of evaluation, selection, and mutation, illustrated in Fig.~\ref{fig:genAlg} is repeated over successive generations, progressively improving the population toward mirror structures that maximize the defined merit function.

\subsection{Optimization Procedure}

\begin{figure}[h]
    \centering
    \includegraphics[width=1\linewidth]{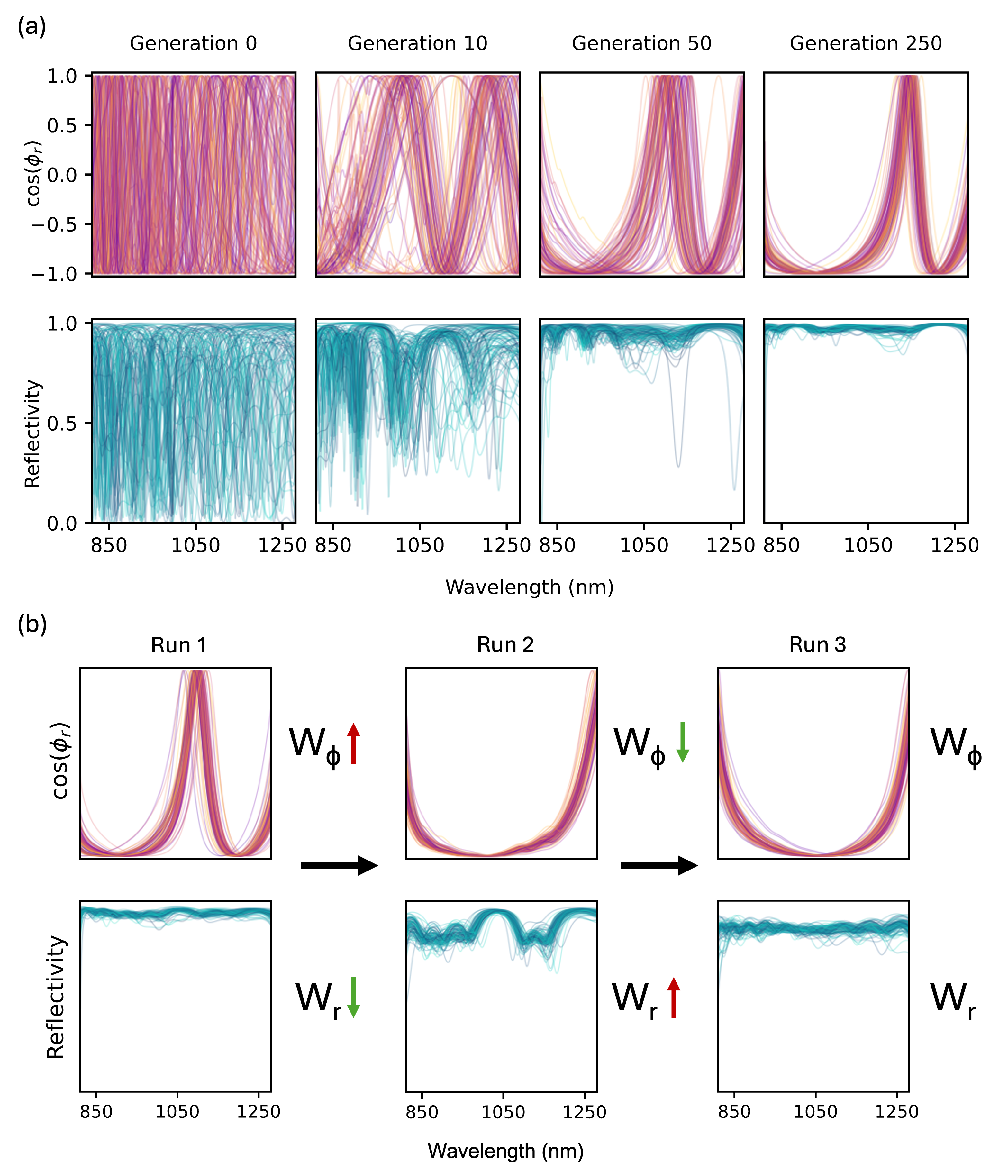}
    \caption{(a) Representative population evolution of the mirror reflectivity and phase complexity within a single genetic algorithm run. Each plot contains 150 candidate mirror structures at the indicated generation, illustrating the convergence toward uniform reflectance and reduced phase oscillations. (b) Evolution of reflectivity and phase across successive genetic algorithm runs as the merit function weights are adjusted. After run 1, the reflectivity is flat but there is still substantial oscillation in the phase. To prioritize decreasing oscillations the reflectivity weight,  $W_r$, is decreased, while the phase weight, $W_\phi$, is increased. Run 2 produces smoother phase behavior at the expense of uniform reflectance, prompting an increase in $W_r$ and decrease in $W_\phi$. This iterative adjustment continues until successive runs yield minimal improvements.}
    \label{fig:evoplot}
\end{figure}

The evolution of the population throughout a representative optimization run is shown in Fig.~\ref{fig:evoplot}, which illustrates the reflectivity and cosine of the reflection phase at generations 0, 10, 50, and 250. Initially, the randomly generated structures show widely varying reflectivity and highly oscillatory reflection phase behavior as shown in Fig.~\ref{fig:evoplot}a. As the algorithm progresses, the population begins to converge towards structures with more uniform reflectivity and smooth phase behavior. By generation 50, the majority of the structures exhibit similar spectral behavior, with further refinement evident by generation 250, as shown in Fig. \ref{fig:evoplot}a. This progression demonstrates the ability of a genetic algorithm to simultaneously improve reflectivity characteristics and reduce the complexity of the wavelength dependent reflection phase.

A single optimization run consists of approximately 500 generations, after which improvements in the population's merit scores begin to diminish, suggesting convergence toward a local maximum or an optimal structure under the current merit criteria. The resulting mirror structure is then evaluated to identify areas for further improvement, and the weighting of the merit function is adjusted accordingly. A subsequent optimization run is initialized using mutations of the highest performing structure from the previous run. This iterative process allows the optimization to progressively refine the mirror design while adjusting the relative importance of reflectivity and phase behavior across successive runs. A cartoon example of this process is illustrated in Fig. \ref{fig:evoplot}b. In the first run, we get a structure with flat reflectivity but non-optimal $\cos(\phi_r)$, so we increase the weighting on the phase and decrease the reflectivity constraints for Run 2, resulting in a population with ideal phase but poor reflectivity. Thus, we reverse the weights again for Run 3, giving us mirrors that satisfy both requirements. In practice, this process takes tens of iterations.

\begin{figure*}[t!]
        \centering
    \includegraphics[width=.7\linewidth]{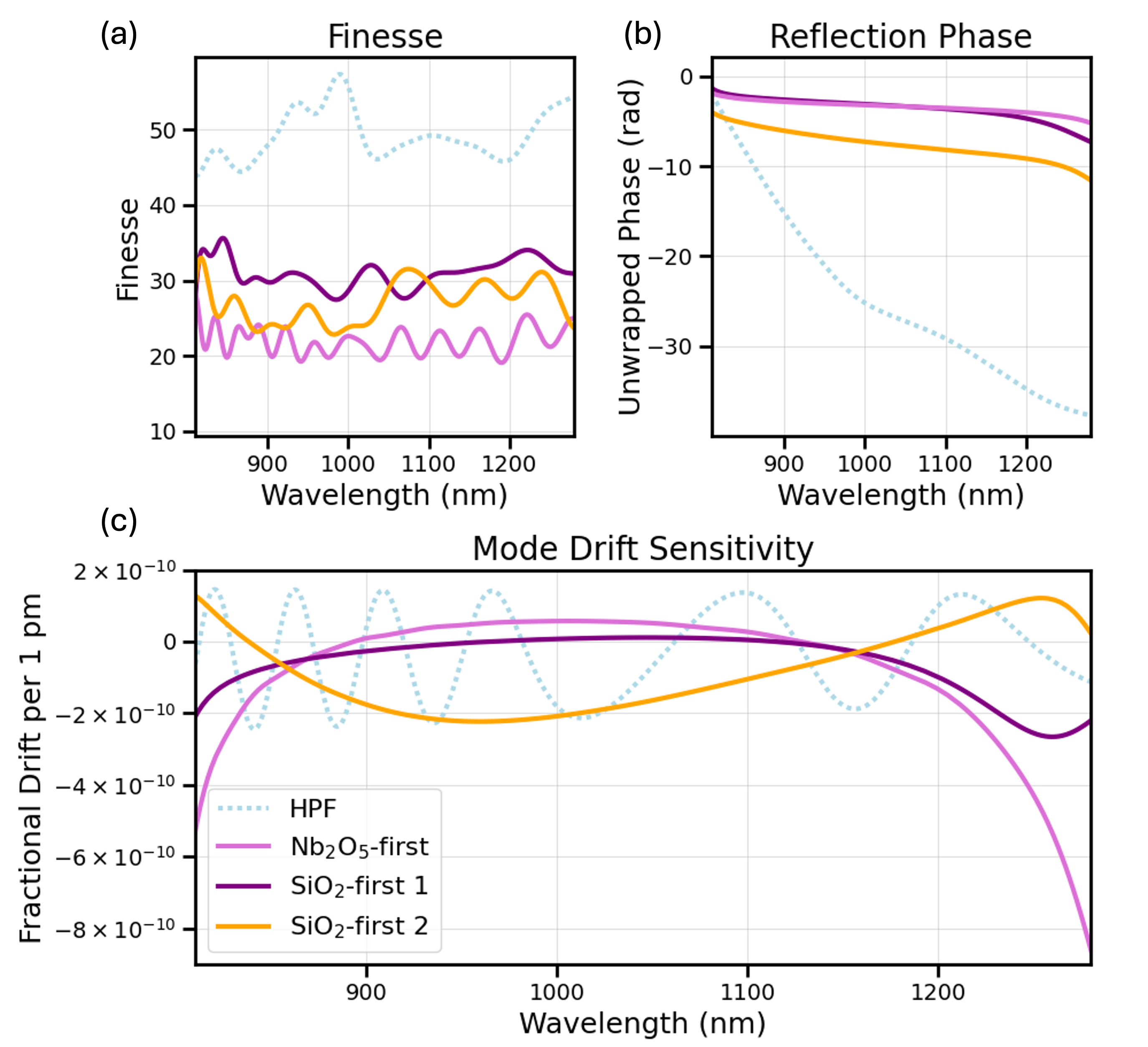}
    \caption{Optical performance of three optimized mirror structures compared with the existing HPF etalon coating over 810-1280 nm bandwidth. (a) Finesse, (b) unwrapped reflection phase, (c) mode drift response per 1 pm (picometer, $10^{-12}$ m) increase in layer thickness of the outermost layer. All three optimized structures exhibit reduced variation in reflection phase and fewer oscillations in mode drift at the expense of finesse.}
    \label{fig:result1}
\end{figure*}

\section{Results and Discussion}

The optimization process demonstrated that incorporating the wavelength-dependent reflection phase into the merit function can produce mirror structures with substantially different chromatic drift behavior from those obtained by focusing on exclusively mirror reflectivity during optimization. By evaluating the reflection phase alongside the average reflectivity and the range of the reflectivity, the algorithm was able to identify structures that suppress rapid oscillations in the phase dependent sensitivity of FP etalon resonances. 

Fig.~\ref{fig:result1} compares three optimized mirror structures with the original HPF coating, illustrating the trade-offs between reflectivity, reflection phase, and chromatic mode drift. The candidates include one structure where the first layer is Nb\textsubscript{2}O\textsubscript{5}, and two SiO\textsubscript{2}-first structures, each with individually optimized layer thicknesses. As shown in Fig.~\ref{fig:result1}b, all three candidates exhibit substantially reduced reflection phase excursion compared with HPF. Over the 810-1280 nm bandwidth, HPF has a total phase excursion of 35.8 radians, while the Nb\textsubscript{2}O\textsubscript{5}-first structure exhibits only 3.3 radians, a reduction of approximately a factor of 11. The two SiO\textsubscript{2}-first candidates have phase excursions of 6.0 and 7.6 radians, corresponding to reductions of approximately factors of 6 and 5, respectively. 

Mode drift sensitivity is calculated by perturbing the thickness of the outermost mirror layer by 0.005 nm, with a corresponding refractive-index change determined from a previously fitted relationship. The cavity length is also adjusted to account for the expansion of the outermost layers on both mirrors. The resulting reflection phase is used to recalculate the resonance frequencies of the etalon, which are matched to their unperturbed counterparts to determine the fractional frequency shift $\Delta f/f$. These shifts are then re-normalized to a 1 pm thickness change to obtain the sensitivity shown in Fig.~\ref{fig:result1}c.

These improvements in phase behavior are reflected in the predicted mode drift sensitivity shown in Fig ~\ref{fig:result1}c. HPF exhibits rapid oscillations in mode drift sensitivity, particularly at shorter wavelengths, wheras all three optimized structures produce substantially smoother chromatic responses. The Nb\textsubscript{2}O\textsubscript{5}-first candidate achieves the smallest phase excursion but exhibits sharp increase in drift sensitivity magnitude at longer wavelengths. In contrast, the first SiO\textsubscript{2}-first candidate maintains relatively small drift sensitivity across most of the bandwidth, making it a promising compromise between reduced phase complexity and drift magnitude. The second SiO\textsubscript{2}-first candidate exhibits greater wavelength dependence, although its response remains considerably smoother than HPF.

However, these improvements in chromatic drift seem to come at the expense of mirror reflectivity. As shown in Fig.~\ref{fig:result1}a, the optimized candidates exhibit a lower finesse than the HPF mirror. The Nb\textsubscript{2}O\textsubscript{5}-first candidate has the lowest finesse, approximately 19–26, despite achieving the smallest phase excursion. The first SiO\textsubscript{2}-first candidate maintains a higher finesse of approximately 28-35, while the second ranges from 22-33. These results illustrate the potentially completing optimization objectives.

The larger amplitude of the Nb\textsubscript{2}O\textsubscript{5}-first candidate's mode drift, despite its small phase excursion, can at least partially be explained by Eq.~\ref{eq:fulldrift}. One of the multiplicative factors on $\cos(\phi_r)$ is $r_0/(r_0^2-1)$. For higher $n_1$, as in the case of an Nb\textsubscript{2}O\textsubscript{5}-first candidate, $|r_0|$ is larger, as is the factor overall. Thus, when compared to the lower index SiO\textsubscript{2}-first candidates, the higher index Nb\textsubscript{2}O\textsubscript{5}-first candidate has an effective amplification term on the mode drift oscillations. 

\section{Conclusion}

In this work, we present a theoretical analysis of the connection between the phase excursion of FP etalon mirrors and the chromatic complexity of their drift and demonstrate a genetic algorithm approach to multilayer mirror design that incorporates reflection phase behavior directly into the merit function. While conventional astro-etalon mirror optimization primarily considers reflectance and its spectral uniformity, the phase of the reflection also influences the resonant frequencies of FP etalons and their sensitivity to perturbations. Including this behavior as an optimization metric provides a method for designing mirror coatings that explicitly accounts for wavelength-dependent mode drift.

Using this approach, we designed mirror candidates with substantially reduced mode drift oscillations, up to a factor of 11 improvement on the phase excursion. Although the candidates have lower finesse, their smoother chromatic response demonstrates the potential of phase-aware optimization for multilayer mirror coatings for astro-etalons. We emphasize that these candidate mirrors were the result of a simple genetic algorithm optimization method and, as such, likely do not represent the true global maxima. More sophisticated techniques or involved optimization runs may enable even more improved mirror designs. We also emphasize that the designs presented here are not necessarily optimized for fabrication, as there may be other considerations, such as internal stress and sensitivity to fabrication errors, that would need to be considered. Rather, these results are meant to validate our proposed metric of phase excursion as a proxy for chromatic drift complexity, demonstrating that it is in fact possible to design mirror candidates at similar reflectivities exhibiting less complex chromatic drift. The results and method presented here should inform the future design of Fabry-Pérot mirrors for extreme precision radial velocity spectrographs, and present a path forward for battling complex, oscillatory chromatic mode drift.

\section{Acknowledgments}
We thank Suvrath Mahadevan and Ryan Terrien for helpful discussions on astro-etalons and optimal drift behavior. This work was supported in part by the NSF through grant 2408296. A.G. acknowledges funding support from the CU Boulder Discovery Learning Apprenticeship Program. M.K.K. acknowledges funding support from the NSF Graduate Research Fellowship Program. The authors declare no competing interests.

\bibliography{sample}

@article{mielke1997measurements,
  title={Measurements of the phase shift on reflection for low-order infrared Fabry--Perot interferometer dielectric stack mirrors},
  author={Mielke, SL and Ryan, RE and Hilgeman, T and Lesyna, L and Madonna, RG and Van Nostrand, WC},
  journal={Applied Optics},
  volume={36},
  number={31},
  pages={8139--8144},
  year={1997},
  publisher={Optical Society of America}
}

@article{chen2010broadband,
  title={Broadband dispersion-free optical cavities based on zero group delay dispersion mirror sets},
  author={Chen, Li-Jin and Chang, Guoqing and Li, Chih-Hao and Benedick, Andrew J and Philips, David F and Walsworth, Ronald L and K{\"a}rtner, Franz X},
  journal={Optics Express},
  volume={18},
  number={22},
  pages={23204--23211},
  year={2010},
  publisher={Optical Society of America}
}

@inproceedings{schwarze2002tunable,
  title={Tunable Fabry-Perot filter for imaging spectroscopy in the infrared},
  author={Schwarze, Craig R and Rentz, Julia R and Carlson, David L and Vaillancourt, Robert M and Genetti, George J and Engel, James R},
  booktitle={Instrumentation for Air Pollution and Global Atmospheric Monitoring},
  volume={4574},
  pages={153--161},
  year={2002},
  organization={SPIE}
}

@article{martin1995synthesis,
  title={Synthesis of optical multilayer systems using genetic algorithms},
  author={Martin, S and Rivory, J and Schoenauer, Marc},
  journal={Applied Optics},
  volume={34},
  number={13},
  pages={2247--2254},
  year={1995},
  publisher={Optical Society of America}
}

@article{garmire2003theory,
  title={Theory of quarter-wave-stack dielectric mirrors used in a thin Fabry-Perot filter},
  author={Garmire, Elsa},
  journal={Applied Optics},
  volume={42},
  number={27},
  pages={5442--5449},
  year={2003},
  publisher={OSA}
}

@article{babic1992analytic,
  title={Analytic expressions for the reflection delay, penetration depth, and absorptance of quarter-wave dielectric mirrors},
  author={Babic, Dubravko I and Corzine, Scott W},
  journal={IEEE Journal of Quantum Electronics},
  volume={28},
  number={2},
  pages={514--524},
  year={1992},
  publisher={IEEE}
}

@article{kondratiev2011thermal,
  title={Thermal noise and coating optimization in multilayer dielectric mirrors},
  author={Kondratiev, NM and Gurkovsky, AG and Gorodetsky, ML},
  journal={Physical Review D—Particles, Fields, Gravitation, and Cosmology},
  volume={84},
  number={2},
  pages={022001},
  year={2011},
  publisher={APS}
}

@article{evans2008thermo,
  title={Thermo-optic noise in coated mirrors for high-precision optical measurements},
  author={Evans, M and Ballmer, Stefan and Fejer, M and Fritschel, P and Harry, G and Ogin, G},
  journal={Physical Review D—Particles, Fields, Gravitation, and Cosmology},
  volume={78},
  number={10},
  pages={102003},
  year={2008},
  publisher={APS}
}

@inproceedings{evans2004optimizing,
  title={Optimizing dielectric mirrors for scanning Fabry Perot interferometers with constant spectral resolution},
  author={Evans, Clinton E},
  booktitle={Photonics North 2004: Photonic Applications in Astronomy, Biomedicine, Imaging, Materials Processing, and Education},
  volume={5578},
  pages={52--59},
  year={2004},
  organization={SPIE}
}

@article{mayor1995jupiter,
  title={A Jupiter-mass companion to a solar-type star},
  author={Mayor, Michel and Queloz, Didier},
  journal={Nature},
  volume={378},
  number={6555},
  pages={355--359},
  year={1995},
  publisher={Nature Publishing Group}
}

@article{burt2025precise,
  title={Precise radial velocities},
  author={Burt, Jennifer A and Dumusque, Xavier and Halverson, Samuel},
  journal={Annual Review of Astronomy and Astrophysics},
  volume={64},
  year={2025},
  publisher={Annual Reviews}
}

@article{kreider2025quantification,
  title={Quantification of broadband chromatic drifts in Fabry--P{\'e}rot resonators for exoplanet science},
  author={Kreider, Molly Kate and Fredrick, Connor and Diddams, Scott A and Terrien, Ryan C and Mahadevan, Suvrath and Ninan, Joe P and Halverson, Samuel and Bender, Chad F and Hearty, Fred and Mitchell, Daniel and others},
  journal={Nature Astronomy},
  volume={9},
  number={4},
  pages={589--597},
  year={2025},
  publisher={Nature Publishing Group UK, London}
}

@inproceedings{gclef-fp,
author = {Andrew Szentgyorgyi and Stuart McMuldroch and Sagi Ben-Ami and Kang-Min Kim and Chan Park and Daniel Baldwin and Stuart Barnes and Daniel Bednarski and Jacob Bean and Patricia Brennan and Baptiste Callendret and Daniel Catropa and Moo-Young Chun and Laird Close and Jeffrey D. Crane and Daniel Durusky and Jason Eastman and Harland Epps and Ian N. Evans and Janet DePonte Evans and Thomas Gauron and Vitor Hartmann and Ofir Hershko and Bi Ho Jang and Jeong-Gyun Jang and Ueejeong Jeong and Andres Jordan and Colby Jurgenson and Jan Kansky and Jihun Kim and Sanghyuk Kim and Yunjong Kim and Sungho Lee and Henrique Lupinari and Jared Males and Kenneth McCracken and Michael McQuade and Claudia Mendes de Oliveira and Rafael Millan-Gabet and Mark Mueller and Jae Sok Oh and Cem Onyuksel and Byeong-Gon Park and Sung-Joon Park and Priscila Pires and William Podgorski and Andreas Seifahrt and Matthew Smith and Joao Steiner and Alan Uomoto and Young-Sam Yu and Joseph Zajac and Rafael Brahm},
title = {{G@M: Design of the Giant Magellan Telescope  Consortium Large Earth Finder (G-CLEF) for operations at the Magellan telescopes.}},
volume = {12184},
booktitle = {Ground-based and Airborne Instrumentation for Astronomy IX},
editor = {Christopher J. Evans and Julia J. Bryant and Kentaro Motohara},
organization = {International Society for Optics and Photonics},
publisher = {SPIE},
pages = {121841N},
year = {2022},
doi = {10.1117/12.2629045},
URL = {https://doi.org/10.1117/12.2629045}
}

@inproceedings{ilocator,
author = {Justin R. Crepp and Jonathan Crass and David King and Andrew Bechter and Eric Bechter and Ryan Ketterer and Robert Reynolds and Philip Hinz and Derek Kopon and David Cavalieri and Louis Fantano and Corina Koca and Eleanya Onuma and Karl Stapelfeldt and Joseph Thomes and Sheila Wall and Steven Macenka and James McGuire and Ronald Korniski and Leonard Zugby and Joshua Eisner and B Scott Gaudi and Fred Hearty and Kaitlin Kratter and Marc Kuchner and Giusi Micela and Matthew Nelson and Isabella Pagano and Andreas Quirrenbach and Christian Schwab and Michael Skrutskie and Alessandro Sozzetti and Charles Woodward and Bo Zhao},
title = {{iLocater: a diffraction-limited Doppler spectrometer for the Large Binocular Telescope}},
volume = {9908},
booktitle = {Ground-based and Airborne Instrumentation for Astronomy VI},
editor = {Christopher J. Evans and Luc Simard and Hideki Takami},
organization = {International Society for Optics and Photonics},
publisher = {SPIE},
pages = {990819},
year = {2016},
doi = {10.1117/12.2233135},
URL = {https://doi.org/10.1117/12.2233135}
}

@INPROCEEDINGS{nirp-fp,
       author = {{Grieves}, Nolan and {Bouchy}, Fran{\c{c}}ois and {Doyon}, Ren{\'e} and {Artigau}, Etienne and {Malo}, Lison and {Sosnowska}, Danuta and {Wildi}, Fran{\c{c}}ois and {Blind}, Nicolas and {Sordet}, Michael and {Segovia}, Alex},
        title = "{NIRPS: the Near-InfraRed Planet Searcher joining HARPS on the 3.6-m}",
    booktitle = {European Planetary Science Congress},
        publisher = {European Planetary Science Congress 2021},
        year = 2021,
        month = sep,
        volume = 15,
          eid = {EPSC2021-555},
        pages = {EPSC2021-555},
          doi = {10.5194/epsc2021-555},
       url = {https://doi.org/10.5194/epsc2021-555}
}

@article{spirou-fp,
	author = {{Cersullo, Federica} and {Wildi, François} and {Chazelas, Bruno} and {Pepe, Francesco}},
	title = {A new infrared Fabry-Pérot-based radial-velocity-reference module for the SPIRou radial-velocity spectrograph},
	DOI= "10.1051/0004-6361/201629972",
	url= "https://doi.org/10.1051/0004-6361/201629972",
	journal = {A\&A},
	year = 2017,
	volume = 601,
	pages = "A102",
}

@inproceedings{KPF-fp,
author = {Steven R. Gibson and Andrew W. Howard and Kodi Rider and Arpita Roy and Jerry Edelstein and Marc Kassis and Jason Grillo and Sam Halverson and Martin M. Sirk and Christopher Smith and Steve Allen and Ashley Baker and Charles Beichman and Bruce Berriman and Thomas Brown and Kelleen Casey and Jason Chin and David Coutts and David Cowley and William Deich and Tobias Feger and Benjamin Fulton and Luke Gers and Yulia Gurevich and Yuzo Ishikawa and Ean James and Sharon Jelinsky and Stephen Kaye and Kyle Lanclos and Adela Li and Scott Lilley and Ben McCarney and Tim Miller and Steve Milner and Timothy J. O'Hanlon and Jacob Pember and Mike Raffanti and Constance Rockosi and Ryan Rubenzahl and Dave Rumph and Dale Sandford and Maureen Savage and Christian Schwab and Andreas Seifahrt and Abby Shaum and Roger Smith and Julian Stuermer and Jim Thorne and Adam Vandenberg and Tod Von Boeckmann and Cindy Wang and Qifan Wang and Marie Weisfeiler and Mavourneen Wilcox and Edward H. Wishnow and Peter Wizinowich and Truman Wold and Anna Wolfenberger},
title = {{Keck Planet Finder: design updates}},
volume = {11447},
booktitle = {Ground-based and Airborne Instrumentation for Astronomy VIII},
editor = {Christopher J. Evans and Julia J. Bryant and Kentaro Motohara},
organization = {International Society for Optics and Photonics},
publisher = {SPIE},
pages = {1144742},
year = {2020},
doi = {10.1117/12.2561783},
URL = {https://doi.org/10.1117/12.2561783}
}

@INPROCEEDINGS{maroonx-fp,
       author = {{St{\"u}rmer}, Julian and {Seifahrt}, Andreas and {Schwab}, Christian and {Bean}, Jacob L.},
        title = "{A rubidium traced white-light etalon calibrator for MAROON-X}",
    booktitle = {Advances in Optical and Mechanical Technologies for Telescopes and Instrumentation II},
         year = 2016,
       editor = {{Navarro}, Ram{\'o}n and {Burge}, James H.},
       series = {Society of Photo-Optical Instrumentation Engineers (SPIE) Conference Series},
       volume = {9912},
        month = jul,
          eid = {991229},
        pages = {991229},
          doi = {10.1117/12.2232865},
       adsurl = {https://ui.adsabs.harvard.edu/abs/2016SPIE.9912E..29S}
}

@inproceedings{harps-fp,
author = {Fran{\c{c}}ois Wildi and Francesco Pepe and Bruno Chazelas and Gaspare Lo Curto and Ch. Lovis},
title = {{A Fabry-Perot calibrator of the HARPS radial velocity spectrograph: performance report}},
volume = {7735},
booktitle = {Ground-based and Airborne Instrumentation for Astronomy III},
editor = {Ian S. McLean and Suzanne K. Ramsay and Hideki Takami},
organization = {International Society for Optics and Photonics},
publisher = {SPIE},
pages = {77354X},
year = {2010},
doi = {10.1117/12.857951},
URL = {https://doi.org/10.1117/12.857951}
}

@INPROCEEDINGS{carmenes-fp,
       author = {{Sch{\"a}fer}, Sebastian and {Guenther}, Eike W. and {Reiners}, Ansgar and {Winkler}, Johannes and {Pluto}, Michael and {Schiller}, J{\"o}rg},
        title = "{Two Fabry-P{\'e}rots and two calibration units for CARMENES}",
    booktitle = {Ground-based and Airborne Instrumentation for Astronomy VII},
         year = 2018,
       editor = {{Evans}, Christopher J. and {Simard}, Luc and {Takami}, Hideki},
       series = {Society of Photo-Optical Instrumentation Engineers (SPIE) Conference Series},
       volume = {10702},
        month = jul,
          eid = {1070276},
        pages = {1070276},
          doi = {10.1117/12.2315241},
       adsurl = {https://ui.adsabs.harvard.edu/abs/2018SPIE10702E..76S}
}

@article{Tang_2023,
doi = {10.3847/1538-3881/acbcc3},
url = {https://dx.doi.org/10.3847/1538-3881/acbcc3},
year = {2023},
month = {mar},
publisher = {The American Astronomical Society},
volume = {165},
number = {4},
pages = {156},
author = {Liang Tang and Zhibo Hao and Huiqi Ye and Yang Zhai and Kai Zhang and Dong Xiao},
title = {Drift Performance and Chromatic Thermal Response of a Temperature Stabilized Solid-etalon Calibrator},
journal = {The Astronomical Journal}
}

@phdthesis{landrytmm,
  author={J. P. Landry},
  title={Optical oblique-incidence reflectivity difference microscopy: Application to label-free detection of reactions in biomolecular microarrays},
  school={University of California, Davis},
  year={2008}
}

@inproceedings{schwab-2016,
author = {C. Schwab and A. Rakich and Q. Gong and S. Mahadevan and S. P. Halverson and A. Roy and R. C. Terrien and P. M. Robertson and F. R. Hearty and E. I. Levi and A. J. Monson and J. T. Wright and M. W. McElwain and C. F. Bender and C. H. Blake and J. St{\"u}rmer and Y. V. Gurevich and A. Chakraborty and L. W. Ramsey},
title = {{Design of NEID, an extreme precision Doppler spectrograph for WIYN}},
volume = {9908},
booktitle = {Ground-based and Airborne Instrumentation for Astronomy VI},
editor = {Christopher J. Evans and Luc Simard and Hideki Takami},
organization = {International Society for Optics and Photonics},
publisher = {SPIE},
pages = {99087H},
year = {2016},
doi = {10.1117/12.2234411},
URL = {https://doi.org/10.1117/12.2234411}
}

@article{Betters:24,
author = {Christopher H. Betters and Sergio G. Leon-Saval and Joss Bland-Hawthorn},
journal = {Appl. Opt.},
number = {14},
pages = {D14--D20},
publisher = {Optica Publishing Group},
title = {Photonic comb: a stabilized single-mode fiber etalon for wavelength calibration},
volume = {63},
month = {May},
year = {2024},
url = {https://opg.optica.org/ao/abstract.cfm?URI=ao-63-14-D14},
doi = {10.1364/AO.515963},
}

@article{Terrien2021,
	doi = {10.3847/1538-3881/abef68},
	url = {https://doi.org/10.3847/1538-3881/abef68},
	year = 2021,
	month = {may},
	publisher = {American Astronomical Society},
	volume = {161},
	number = {6},
	pages = {252},
	author = {Ryan C. Terrien and Joe P. Ninan and Scott A. Diddams and Suvrath Mahadevan and Samuel Halverson and Chad Bender and Connor Fredrick and Fred Hearty and Jeff Jennings and Andrew J. Metcalf and Andrew Monson and Arpita Roy and Christian Schwab and Gu{\dj}mundur Stef{\'{a}}nsson},
	title = {Broadband Stability of the {Habitable} {Zone} {Planet} {Finder} {Fabry}-{P\'erot} Etalon Calibration System: Evidence for Chromatic Variation},
	journal = {The Astronomical Journal}
}

@Article{Kreider2022,
author={Kreider, Molly Kate
and Rehan, Abdul Qadeer
and Kent, Robert. M.
and Bezerra, Anibal T.
and Rebello Sousa Dias, Mariama},
title={Al-Au Thin Films for Thermally Stable and Highly Sensitive Plasmonic Sensors},
journal={The Journal of Physical Chemistry C},
year={2022},
month={Mar},
day={31},
publisher={American Chemical Society},
volume={126},
number={12},
pages={5628-5639},
issn={1932-7447},
doi={10.1021/acs.jpcc.1c10655},
url={https://doi.org/10.1021/acs.jpcc.1c10655}
}

@article{Jennings:20,
author = {Jeff Jennings and Ryan Terrien and Connor Fredrick and Michael Grisham and Mark Notcutt and Samuel Halverson and Suvrath Mahadevan and Scott A. Diddams},
journal = {OSA Continuum},
number = {5},
pages = {1177--1193},
publisher = {Optica Publishing Group},
title = {Frequency stability of the mode spectrum of broad bandwidth {Fabry}-{P\'erot} interferometers},
volume = {3},
month = {May},
year = {2020},
url = {http://opg.optica.org/osac/abstract.cfm?URI=osac-3-5-1177},
doi = {10.1364/OSAC.393551},
}

@article{Schwab_2015,
	doi = {10.1086/682879},
	url = {https://doi.org/10.1086/682879},
	year = 2015,
	month = {sep},
	publisher = {{IOP} Publishing},
	volume = {127},
	number = {955},
	pages = {880--889},
	author = {C. Schwab and J. Stürmer and Y. V. Gurevich and T. Führer and S. K. Lamoreaux and T. Walther and A. Quirrenbach},
	title = {Stabilizing a {Fabry}-{P\'erot} Etalon Peak to 3~cm~s for Spectrograph Calibration},
	journal = {Publications of the Astronomical Society of the Pacific}
}

@article{Fischer_2016,
	doi = {10.1088/1538-3873/128/964/066001},
	url = {https://doi.org/10.1088/1538-3873/128/964/066001},
	year = 2016,
	month = {may},
	publisher = {{IOP} Publishing},
	volume = {128},
	number = {964},
	pages = {066001},
	author = {Debra A. Fischer and Guillem Anglada-Escude and Pamela Arriagada and Roman V. Baluev and Jacob L. Bean and Francois Bouchy and Lars A. Buchhave and Thorsten Carroll and Abhijit Chakraborty and Justin R. Crepp and Rebekah I. Dawson and Scott A. Diddams and Xavier Dumusque and Jason D. Eastman and Michael Endl and Pedro Figueira and Eric B. Ford and Daniel Foreman-Mackey and Paul Fournier and Gabor F{\H{u}}r{\'{e}}sz and B. Scott Gaudi and Philip C. Gregory and Frank Grundahl and Artie P. Hatzes and Guillaume H{\'{e}}brard and Enrique Herrero and David W. Hogg and Andrew W. Howard and John A. Johnson and Paul Jorden and Colby A. Jurgenson and David W. Latham and Greg Laughlin and Thomas J. Loredo and Christophe Lovis and Suvrath Mahadevan and Tyler M. McCracken and Francesco Pepe and Mario Perez and David F. Phillips and Peter P. Plavchan and Lisa Prato and Andreas Quirrenbach and Ansgar Reiners and Paul Robertson and Nuno C. Santos and David Sawyer and Damien Segransan and Alessandro Sozzetti and Tilo Steinmetz and Andrew Szentgyorgyi and St{\'{e}}phane Udry and Jeff A. Valenti and Sharon X. Wang and Robert A. Wittenmyer and Jason T. Wright},
	title = {State of the Field: Extreme Precision Radial Velocities},
	journal = {Publications of the Astronomical Society of the Pacific}
}

@article{schmidt2022chromatic,
   title={Chromatic drift of the Espresso Fabry-Pérot etalon},
   volume={664},
   ISSN={1432-0746},
   url={http://dx.doi.org/10.1051/0004-6361/202243270},
   DOI={10.1051/0004-6361/202243270},
   journal={Astronomy \& Astrophysics},
   publisher={EDP Sciences},
   author={Schmidt, Tobias M. and Chazelas, Bruno and Lovis, Christophe and Dumusque, Xavier and Bouchy, François and Pepe, Francesco and Figueira, Pedro and Sosnowska, Danuta},
   year={2022},
   month=aug, pages={A191} }

@inproceedings{suvrath2012,
author = {Suvrath Mahadevan and Lawrence Ramsey and Chad Bender and Ryan Terrien and Jason T. Wright and Sam Halverson and Fred Hearty and Matt  Nelson and Adam Burton and Stephen Redman and Steven Osterman and Scott Diddams and James Kasting and Michael Endl and Rohit Deshpande},
title = {{The {Habitable-zone} {Planet} {Finder}: a stabilized fiber-fed {NIR} spectrograph for the {Hobby}-{Eberly} {Telescope}}},
volume = {8446},
booktitle = {Ground-based and Airborne Instrumentation for Astronomy IV},
editor = {Ian S. McLean and Suzanne K. Ramsay and Hideki Takami},
organization = {International Society for Optics and Photonics},
publisher = {SPIE},
pages = {624 -- 637},
year = {2012},
doi = {10.1117/12.926102},
URL = {https://doi.org/10.1117/12.926102}
}

\end{document}